\documentclass[sigconf]{acmart}

\usepackage{algorithm}
\usepackage{algorithmic}
\usepackage{multirow}
\usepackage{colortbl}
\usepackage{subcaption}

\newcommand{\ours}[1]{\cellcolor{black!8}\textbf{#1}}
\newcommand{\oursrow}{\rowcolor{black!8}}

\AtBeginDocument{%
  }

\copyrightyear{2026}
\acmYear{2026}
\setcopyright{cc}
\setcctype{by}
\acmConference[ICMR '26]{International Conference on Multimedia Retrieval}{June 16--19, 2026}{Amsterdam, Netherlands}
\acmBooktitle{International Conference on Multimedia Retrieval (ICMR '26), June 16--19, 2026, Amsterdam, Netherlands}
\acmDOI{10.1145/3805622.3810580}
\acmISBN{979-8-4007-2617-0/2026/06}

\begin{document}

\title{MCHRAG: Multi-Centroid Hierarchical Indexing for Efficient Incremental RAG}

\author{Yuan Ren}
\authornote{These authors contributed equally to this work.}
\email{renyuan24@mails.ucas.ac.cn}
\affiliation{%
  \institution{Institute of Automation, Chinese Academy of Sciences}
  \city{Beijing}
  \country{China}
}

\author{Mingxue Liao}
\authornotemark[1]
\email{mingxue.liao@ia.ac.cn}
\affiliation{%
  \institution{Institute of Automation, Chinese Academy of Sciences}
  \city{Beijing}
  \country{China}
}

\author{Gang Zhou}
\email{zhougang2023@bupt.edu.cn}
\affiliation{%
  \institution{School of Artificial Intelligence, Beijing University of Posts and Telecommunications}
  \city{Beijing}
  \country{China}
}

\author{Jinxing Peng}
\email{jinxing.peng@ia.ac.cn}
\affiliation{%
  \institution{Institute of Automation, Chinese Academy of Sciences}
  \city{Beijing}
  \country{China}
}

\author{Pin Lv}
\authornote{Corresponding author.}
\email{pin.lv@ia.ac.cn}
\affiliation{%
  \institution{Institute of Automation, Chinese Academy of Sciences}
  \city{Beijing}
  \country{China}
}


\begin{abstract}
Retrieval-Augmented Generation (RAG) over dynamically growing long-text corpora demands indexing mechanisms that are both efficient and update-friendly.
Prior graph- and hierarchy-augmented RAG systems often rely on LLM-based summarization or entity--relation extraction during indexing and maintenance, incurring high construction latency and substantial token cost.
We propose MCHRAG, a hierarchical semantic routing framework based on a Multi-Centroid Routing Tree designed for streaming updates.
MCHRAG first partitions embeddings into coarse hash buckets via hyperplane locality-sensitive hashing, then builds a coarse-to-fine routing hierarchy in the embedding space, where each \emph{tree node} (including leaf \emph{buckets}) is represented by a small set of vector prototypes with radius constraints.
Both retrieval and incremental insertion follow the same top-down routing to select a small set of leaf buckets, followed by exact similarity reranking within routed candidates, enabling bounded candidate size with high recall.
By eliminating LLM-dependent indexing and maintenance, MCHRAG achieves zero indexing and update token consumption while substantially reducing construction and update latency.
Extensive experiments on long-context and multi-document QA benchmarks show that MCHRAG matches or improves retrieval quality, especially recall under distractor-heavy settings, with significantly lower build and update costs.
\end{abstract}



\maketitle

\raggedbottom

\section{Introduction}
Retrieval-Augmented Generation (RAG)~\cite{lewis2020retrieval} has become a dominant paradigm for grounding large language models (LLMs) with external knowledge, improving factuality and controllability in knowledge-intensive tasks such as question answering, enterprise search, and scientific analysis~\cite{DBLP:journals/corr/abs-2312-10997,huang2025survey,li2022survey}. 
RAG retrieves relevant evidence from an external corpus and conditions generation on the retrieved chunks, mitigating hallucination and knowledge staleness. 
In multimedia information retrieval, the same paradigm increasingly relies on embedding-based retrieval over heterogeneous corpora (e.g., text, images, videos) where items are indexed as dense vectors, making efficient indexing and updates equally critical.

\begin{figure}[t]
  \centering
  \includegraphics[width=\columnwidth]{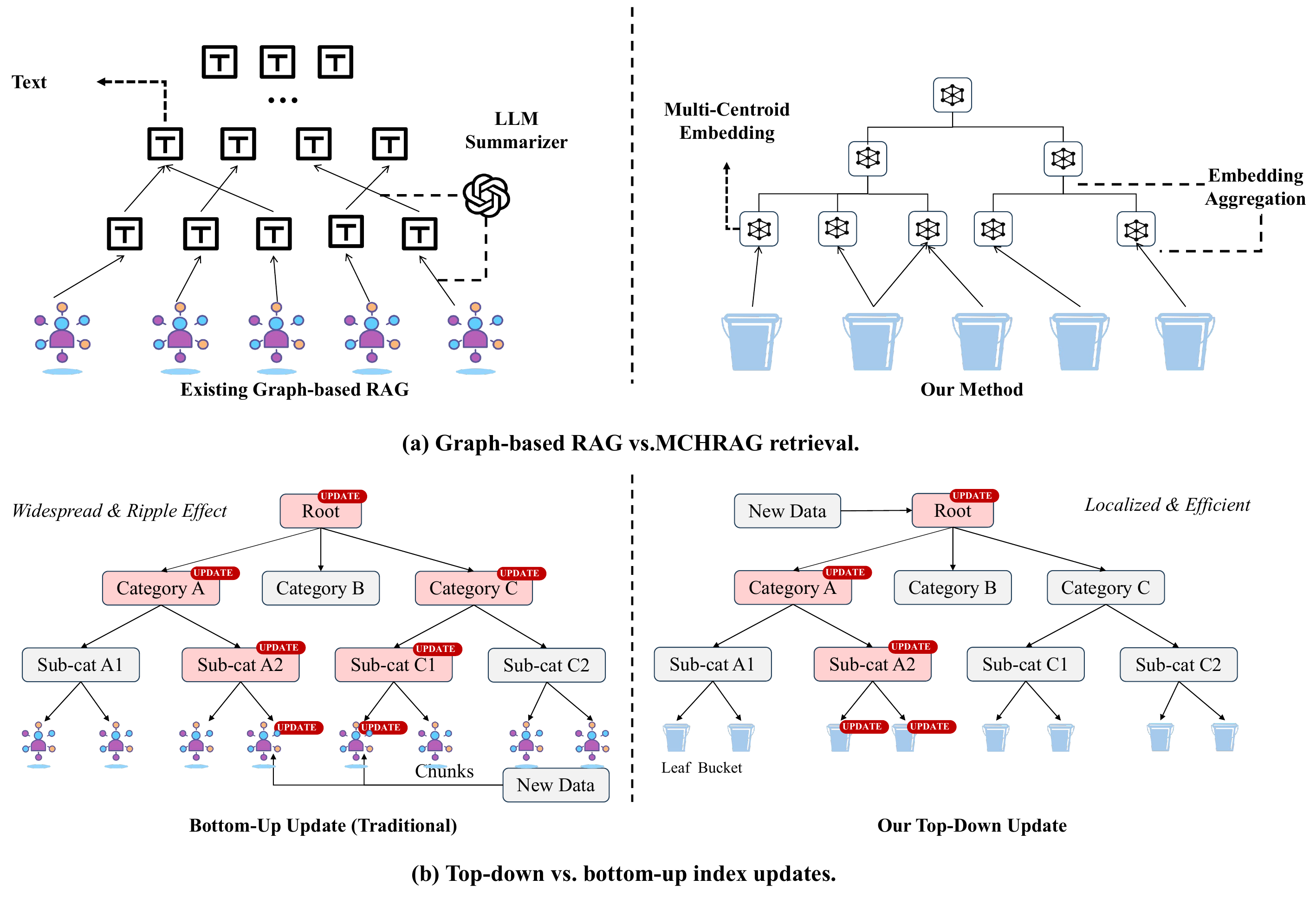}
  \caption{\textbf{MCHRAG vs.\ Graph-based RAG.} Graph-based pipelines often require LLM-driven summarization or graph construction during indexing, whereas MCHRAG performs token-free semantic routing in the embedding space (a). Under dynamic growth, bottom-up updates can trigger widespread recomputation, while MCHRAG (b) applies localized top-down updates within a small tree region.}
\label{fig:motivation}
\end{figure}

\begin{figure*}[t]
\centering
\includegraphics[width=0.95\textwidth]{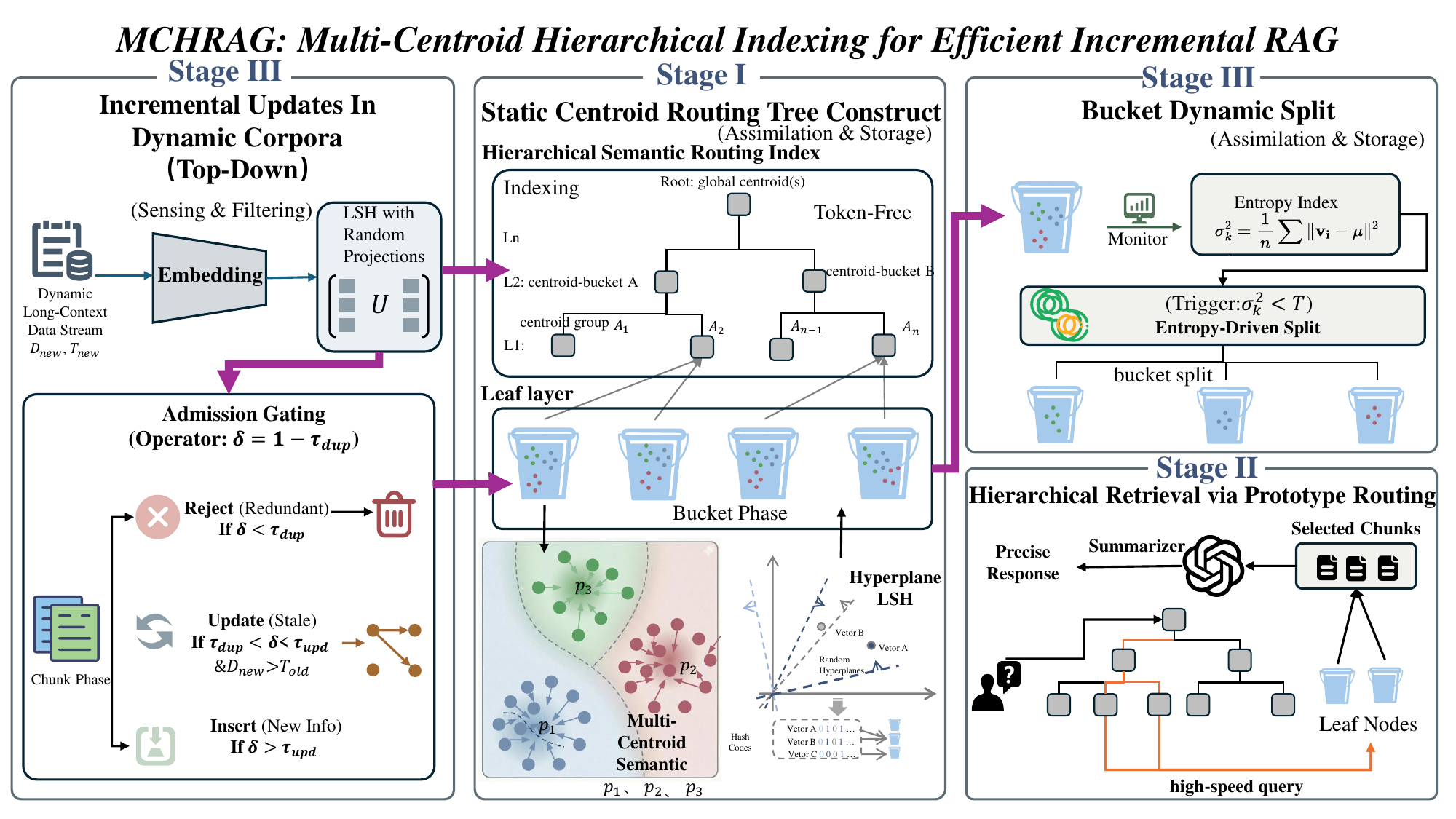}
\caption{
Overall framework of MCHRAG. A token-free Multi-Centroid Hierarchical Routing Tree is maintained in embedding space.
New chunks are admitted and routed top-down to leaf buckets; an entropy-based purity monitor triggers bucket splits,
updating only the affected buckets and their ancestors.
Queries follow the same coarse-to-fine prototype routing and return results by exact reranking within the routed leaves.
}
\label{framework}
\end{figure*}

However, real-world deployment remains challenging when corpora are \emph{dynamic} and documents are \emph{long-form} (e.g., manuals, reports, policies)~\cite{raptor}. 
A flat dense retrieval pipeline requires scoring a query against a large embedding collection, which leads to high latency at scale and motivates approximate nearest neighbor indexing such as HNSW~\cite{HNSW}. 
More critically, when the corpus grows continuously, updating an index while preserving both quality and bounded latency is non-trivial; even high-performance vector indices often rely on maintenance heuristics or periodic rebuilding to mitigate the well-known ``freshness'' challenge~\cite{jayaram2019diskann}. 
These challenges call for indexing mechanisms that are both \emph{structured} and \emph{incremental}.

To improve over flat retrieval, recent RAG systems build structured or hierarchical indexes. 
GraphRAG~\cite{graphrag} constructs document graphs via entity--relation extraction to support structured retrieval and aggregation. 
LightRAG~\cite{lightrag} simplifies graph construction and traversal, while HippoRAG~\cite{HippoRAG} organizes chunks with an associative memory-inspired hierarchy. 
RAPTOR~\cite{raptor} builds a tree index by recursive clustering and summary generation, enabling retrieval at multiple semantic granularities. 
These approaches show the benefits of structure for retrieval quality and efficiency.
Despite progress, most structured RAG pipelines rely on LLMs during indexing (e.g., summarization or entity extraction), incurring substantial token cost and construction latency~\cite{raptor,graphrag,lightrag}. 
Moreover, imperfect extraction and summarization can introduce redundancy and semantic drift, which may degrade retrieval precision at scale. 
In addition, many methods remain update-unfriendly: incremental changes often trigger expensive re-summarization, re-clustering, or re-balancing beyond the affected data~\cite{erarag,han2025rag}. 
This leaves a gap for an LLM-independent, robust, and truly incremental indexing mechanism.

To address the above issues, we propose MCHRAG, a zero-LLM-token incremental RAG framework based on a Multi-Centroid Hierarchical(MCH) Routing Tree. 
As illustrated in Figure~\ref{fig:motivation}, MCH eliminates LLM involvement during index construction and maintenance, relying only on vector operations in the embedding space. 
MCH builds a hierarchical semantic routing tree in which each node is represented by a small set of prototypes rather than a single centroid, improving robustness to multi-mode semantic distributions and reducing semantic drift and redundancy. 
Both retrieval and updates use the same top-down routing: the search space is progressively narrowed from coarse to fine semantics, and exact reranking is performed only within routed leaf buckets. 
Crucially, updates are strictly local: newly arriving chunks are routed to a small set of candidate buckets, and modifications are confined to the affected leaf and its ancestor path, avoiding costly global rebuilding.

\raggedbottom

\section{Related Work}

\subsection{Retrieval-Augmented Generation}
Retrieval-Augmented Generation (RAG)~\cite{lewis2020retrieval} grounds LLMs with external evidence to reduce hallucinations and improve factuality.
Early dense retrievers such as DPR~\cite{DPR} and Contriever~\cite{contriever} retrieve passages via embedding similarity, but typically operate over flat chunk collections and may miss the global structure needed for complex, multi-hop questions.
Recent work therefore augments RAG with explicit structure.
Graph-based systems (e.g., GraphRAG~\cite{graphrag}, HippoRAG~\cite{HippoRAG}) organize corpus information using entity--relation signals or structured memories to facilitate multi-step evidence aggregation.
Hierarchical approaches such as RAPTOR~\cite{raptor} recursively cluster chunks and build tree indices with LLM-generated summaries, enabling retrieval at multiple abstraction levels.
While these structure-aware RAG frameworks can improve retrieval robustness, many of them rely on LLM calls during indexing (e.g., summarization or semantic labeling), which introduces substantial token cost and construction latency in large-scale or frequently updated corpora.

\subsection{Hierarchical Indexing and Semantic Clustering}
Efficient large-scale retrieval is often built upon Approximate Nearest Neighbor (ANN) indices.
HNSW~\cite{HNSW} is a widely adopted graph-based ANN structure with logarithmic-time search in practice, but it does not explicitly enforce semantic grouping or coarse-to-fine routing.
To inject semantic structure, clustering-based routing and hierarchical partitioning have been explored.
For example, MEMWALKER~\cite{lin2024semisupervised} supports navigation through a summary tree, while hierarchical clustering (e.g., hierarchical $k$-means~\cite{knn}) and cluster-centric partitioning (e.g., Clusters-of-Interest~\cite{Chen_2025_ICCV}) prune the search space by grouping embeddings.
This clustering-and-pruning paradigm is also widely used in practical vector search systems, such as partition-based retrieval in FAISS~\cite{johnson2017billion} and ScaNN~\cite{guo2020scann}.
A common limitation is that clusters are often represented by a single centroid or by rigid geometric partitions, which can be brittle under multi-mode semantics and may lead to representational drift as data evolves.
In contrast, our Multi-Centroid Hierarchical(MCH) index supports coarse-to-fine semantic routing with multi-centroid representations and local splits to maintain bucket purity under growth.

\subsection{Incremental Indexing for Dynamic Corpora}
Dynamic corpora pose additional challenges: indices must support frequent insertions while preserving search quality and bounded latency.
Many high-performance vector indices are optimized for mostly static datasets; even when insertions are supported, update-induced drift can degrade graph or partition quality, requiring periodic maintenance (e.g., merges or rebuilds), often referred to as the ``freshness'' challenge~\cite{jayaram2019diskann,singh2021freshdiskann}.
Alternative directions include leveraging external search for freshness (e.g., FreshLLMs~\cite{vu2024freshllms}), or studying streaming and continual retrieval and ingestion pipelines~\cite{wang2024dd_rotir,10157796}.
However, these approaches may not directly address low-cost maintenance for private, continuously growing knowledge bases under strict latency and budget constraints.
Our method tackles this setting with a top-down routing update mechanism that confines changes to a small local region of the tree, avoiding global rebuilds.

\begin{algorithm}[t]
\caption{Static MCHRAG Construction}
\label{alg:static_crt_compact}
\begin{algorithmic}[1]
\REQUIRE Normalized embeddings $\{\mathbf{e}_i\}$; hyperplanes $\{\mathbf{h}_j\}_{j=1}^m$; beam $W$; slack $\varepsilon$;
$B_{\max}$; $C_{\max}$; $root_{\max}$; prototypes $K$; quantile $\rho$.
\ENSURE Root set $\mathcal{R}$.

\STATE Sample hyperplanes $\{\mathbf{h}_j\}_{j=1}^m$ and partition embeddings into coarse buckets $\{\mathcal{D}_\kappa\}$ by $g(\mathbf{e})$
\STATE $\mathcal{R}\leftarrow\emptyset$
\FOR{each coarse bucket $\mathcal{D}_\kappa$}
  \STATE $\mathcal{B}\leftarrow\emptyset$
  \FOR{each embedding $\mathbf{e}\in\mathcal{D}_\kappa$}
    \STATE $b^*\leftarrow \textsc{RouteByPrototypes}(\mathbf{e},\mathcal{B},W)$
    \STATE $b^*\leftarrow \textsc{InsertOrCreate}(\mathbf{e}, b^*, \mathcal{B}, \varepsilon)$
    \STATE \textsc{UpdateNodeStats}($b^*, K, \rho$) \hfill // update prototypes $\mathcal{P}(b^*)$ and radius $r_{b^*}$
    \STATE \textbf{Gate rule:} insert only if $\min_{\mathbf{p}\in\mathcal{P}(b^*)} d(\mathbf{e},\mathbf{p}) \le (1+\varepsilon)\,r_{b^*}$; otherwise create a new bucket
    \IF{$|I_{b^*}|>B_{\max}$}
      \STATE \textsc{SplitBinary}($b^*$); \textsc{UpdateNodeStats}(\textit{children}, $K, \rho$)
    \ENDIF
  \ENDFOR

  \STATE $\mathcal{L}\leftarrow\mathcal{B}$
  \WHILE{$|\mathcal{L}|>root_{\max}$}
    \STATE $\mathcal{L}\leftarrow \textsc{BuildParents}(\mathcal{L}, W, C_{\max}, K, \rho$)
    \STATE \textbf{If} a parent violates $C_{\max}$, apply \textsc{SplitBinary} on its children and update stats
  \ENDWHILE
  \STATE $\mathcal{R}\leftarrow \mathcal{R}\cup \mathcal{L}$
\ENDFOR
\RETURN $\mathcal{R}$
\end{algorithmic}
\end{algorithm}

\section{Methodology}
\textbf{Overview.} As shown in Figure~\ref{framework}, MCHRAG consists of three stages. \textbf{Stage I: Static Multi-Centroid Hierarchical Construction.} We build a token-free hierarchical index in embedding space using optional hyperplane LSH for coarse bucketing and multi-centroid node representations. \textbf{Stage II: Hierarchical Retrieval.} Queries are routed top-down through the hierarchy to collect a small set of candidate leaf buckets for exact reranking. \textbf{Stage III: Incremental Update.} New chunks are inserted through the same top-down routing process, and only the affected local buckets and ancestor nodes are updated.

\raggedbottom
\subsection{Preliminaries and Problem Definition}
\label{subsec:preliminaries}
We consider a dynamically growing corpus segmented into retrievable text chunks. Let $\mathcal{D}=\{x_1,x_2,\dots,x_N\}$ denote the chunk corpus, where each $x_i$ is produced by a fixed chunking strategy with a maximum length of $L$ tokens. 

To enable semantic retrieval, we use a pretrained encoder $f_\theta(\cdot)$ to map text into a $d$-dimensional embedding space. By applying the $\ell_2$ norm (denoted as $\|\cdot\|_2$), we project the text into a unit hypersphere $\mathbb{S}^{d-1}$. Specifically, the embedding for chunk $x_i$ is defined as $\mathbf{e}_i = f_\theta(x_i) / \|f_\theta(x_i)\|_2$, and for a query $q$ as $\mathbf{q} = f_\theta(q) / \|f_\theta(q)\|_2$. Relevance is measured using cosine similarity $s(\mathbf{q},\mathbf{e}_i) = \mathbf{q}^\top\mathbf{e}_i$, and the corresponding cosine \emph{dissimilarity} is $d(\mathbf{q},\mathbf{e}_i) = 1 - \mathbf{q}^\top\mathbf{e}_i$.

\begin{algorithm}[t]
\caption{MCH routing tree Incremental Update}
\label{alg:crt_update}
\begin{algorithmic}[1]
\REQUIRE Index $\mathcal{I}$ with roots $\mathcal{R}$; new chunk $x$; $\varepsilon,B_{\min},B_{\max},C_{\max},W,\rho$.
\ENSURE Updated index $\mathcal{I}$.

\STATE $\mathbf{e} \leftarrow \mathrm{norm}(f_\theta(x))$

\STATE \COMMENT{Top-down routing to candidate leaves}
\STATE $\mathcal{B}_0 \leftarrow \textsc{TopDownRoute}(\mathcal{R},\mathbf{e},W)$
\STATE $b^* \leftarrow \arg\min_{b\in\mathcal{B}_0}\ \min_{\mathbf{p}\in\mathcal{P}(b)} d(\mathbf{e},\mathbf{p})$
\STATE $d^* \leftarrow \min_{\mathbf{p}\in\mathcal{P}(b^*)} d(\mathbf{e},\mathbf{p})$

\STATE \COMMENT{Radius-gated insertion (or create a new leaf)}
\IF{$d^* \le (1+\varepsilon)\,r_{b^*}$ \OR $|I_{b^*}|<B_{\min}$}
  \STATE $I_{b^*} \leftarrow I_{b^*}\cup\{x\}$; $u\leftarrow b^*$
\ELSE
  \STATE Create $b_{\text{new}}$ with $I_{b_{\text{new}}}=\{x\}$; attach locally; $u\leftarrow b_{\text{new}}$
\ENDIF

\STATE \COMMENT{Local maintenance: update and split along ancestor path}
\WHILE{$u \neq \text{NULL}$}
  \STATE Recompute centroid and radius of $u$ from members or children (as in Sec.~\ref{sec:static_crt})
  \IF{(leaf and $|I_u|>B_{\max}$) \OR (internal and $|\mathrm{Ch}(u)|>C_{\max}$)}
     \STATE Split $u$ into $(u_1,u_2)$; replace $u$ by $(u_1,u_2)$ in parent
  \ENDIF
  \STATE $u \leftarrow \text{Parent}(u)$
\ENDWHILE
\end{algorithmic}
\end{algorithm}

Given a query $q$, the retrieval goal is to return the Top-$K$ evidence chunks:
\begin{equation}
R_q = \operatorname{TopK}_{x_i \in \mathcal{D}} \left( \mathbf{q}^\top \mathbf{e}_i \right).
\end{equation}

However, linear scanning over all $N$ chunks is prohibitively expensive at scale. Practical systems therefore adopt a two-stage paradigm: an index first produces a small candidate set $\mathcal{C}(\mathbf{q}) \subseteq \mathcal{D}$ (where $|\mathcal{C}(\mathbf{q})| \ll |\mathcal{D}|$), obtained via fast routing and approximate search over the index, and then performs exact scoring only within this set, yielding $\widehat{R}_q = \operatorname{TopK}_{x_i \in \mathcal{C}(\mathbf{q})} \left( \mathbf{q}^\top\mathbf{e}_i \right)$.

We focus on the \textbf{dynamic} corpus setting where new chunks arrive continuously. Let $\mathcal{D}_t$ be the corpus at time $t$; the updated corpus is denoted as $\mathcal{D}_{t+1} = \mathcal{D}_t \cup \Delta\mathcal{D}_t$. Since rebuilding a global index after each update is impractical due to the growth of construction cost and latency with $|\mathcal{D}_t|$, our goal is to maintain an index whose update cost depends primarily on the increment $|\Delta\mathcal{D}_t|$ and minor local adjustments, while preserving fast approximate Top-$K$ retrieval performance.

\raggedbottom
\subsection{Static Centroid Routing Tree Construction}
\label{sec:static_crt}

We build a Multi-Centroid Hierarchical(MCH) routing tree over $N$ $\ell_2$-normalized embeddings
$\{\mathbf{e}_i\}_{i=1}^N \subset \mathbb{R}^d$. 
We use cosine dissimilarity
$d(\mathbf{a},\mathbf{b}) = 1-\mathbf{a}^\top\mathbf{b}$.

\paragraph{LSH-guided coarse bucketing.}
To reduce the top-level search space at negligible cost, we apply hyperplane LSH before building MCH routing tree.
With $m$ random hyperplanes $\{\mathbf{h}_j\}_{j=1}^m$, each embedding is mapped to a binary key
\begin{equation}
g(\mathbf{e})=\big[\mathbb{I}(\mathbf{h}_1^\top\mathbf{e}\ge0),\dots,\mathbb{I}(\mathbf{h}_m^\top\mathbf{e}\ge0)\big],
\end{equation}
so cosine-near embeddings collide with higher probability~\cite{indyk1998approximate,charikar2002similarity}.
MCH routing tree construction then proceeds independently within each coarse bucket (and queries are routed to the corresponding bucket(s) first).

\paragraph{Node representation: multi-centroid with robust radius.}
MCH routing tree consists of a leaf bucket set $\mathcal{B}$ and upper routing layers ending at a compact root set $\mathcal{R}$.
Each node $u$ corresponds to a member index set $I_u$ and maintains a small prototype set 
$\mathcal{P}(u)=\{\mathbf{p}_{u,1},\dots,\mathbf{p}_{u,K_u}\}$ with $K_u=3$ by default.
Given $\ell_2$-normalized embeddings $\{\mathbf{e}_i\}_{i\in I_u}$,
the prototypes are computed via spherical k-means by minimizing
\begin{equation}
\min_{\{\mathbf{p}_{u,k}\}} 
\sum_{i\in I_u} 
\min_{k} 
\left(1 - \mathbf{e}_i^\top \mathbf{p}_{u,k}\right),
\quad \text{s.t. } \|\mathbf{p}_{u,k}\|_2=1.
\end{equation}
The prototypes are initialized using k-means++ over $\{\mathbf{e}_i\}_{i\in I_u}$,
and iteratively updated by assigning each $\mathbf{e}_i$ to its nearest prototype
and recomputing
\begin{equation}
\mathbf{p}_{u,k}
=
\mathrm{norm}\!\left(
\frac{1}{|\mathcal{C}_{u,k}|}
\sum_{i\in \mathcal{C}_{u,k}}
\mathbf{e}_i
\right).
\end{equation}
The single-centroid case is recovered by setting $K_u=1$.
We measure the node coverage by a robust radius defined on the nearest prototype:
\begin{equation}
r_u = Q_\rho\!\left(\left\{ 
\min_{\mathbf{p}\in\mathcal{P}(u)} 
(1-\mathbf{e}_i^\top \mathbf{p}) 
\ \middle|\ i\in I_u 
\right\}\right),
\end{equation}
where $Q_\rho(\cdot)$ denotes the $\rho$-quantile (e.g., $\rho=0.9$).

\paragraph{Leaf bucketing (online routing with radius gating).}
Embeddings are processed sequentially.
For each $\mathbf{e}_i$, we shortlist candidate buckets by a beam of width $W$ using prototype similarity
(best-matching prototype per bucket):
\begin{equation}
\mathcal{B}_W(i)=\operatorname{TopW}_{b\in\mathcal{B}}
\Big(\max_{\mathbf{p}\in\mathcal{P}(b)} \mathbf{e}_i^\top\mathbf{p}\Big).
\end{equation}
We then pick the best bucket by nearest-prototype distance:
\begin{equation}
b^*=\arg\min_{b\in\mathcal{B}_W(i)} \min_{\mathbf{p}\in\mathcal{P}(b)} d(\mathbf{e}_i,\mathbf{p}).
\end{equation}
To keep buckets semantically cohesive, we apply \emph{radius gating}:
\begin{equation}
\min_{\mathbf{p}\in\mathcal{P}(b^*)} d(\mathbf{e}_i,\mathbf{p}) \le (1+\varepsilon)\, r_{b^*}.
\end{equation}
If the condition holds, we insert $\mathbf{e}_i$ into $b^*$ and update $\mathcal{P}(b^*)$ and $r_{b^*}$; otherwise we start a new bucket.
(When $K_u>1$, prototypes can be maintained by a lightweight local spherical $K$-means with small $K_u$ on the bucket members.)

\begin{table*}[!htbp]
\centering
\caption{Static full-corpus QA performance (Accuracy and Recall, \%) using Qwen3-32B as the reader and BGE-m3 embeddings. MCHRAG is highlighted; best scores are underlined.}
\label{tab:retrieval_quality}

\setlength{\tabcolsep}{10pt}
\renewcommand{\arraystretch}{1.12}
\small

\resizebox{\textwidth}{!}{%
\begin{tabular}{l|cc|c|cc|cc|cc}
\toprule
\multirow{2}{*}{Method} &
\multicolumn{2}{c|}{PopQA} &
\multicolumn{1}{c|}{QuALITY} &
\multicolumn{2}{c|}{HotpotQA} &
\multicolumn{2}{c|}{MuSiQue} &
\multicolumn{2}{c}{2WikiMultiHopQA} \\
\cmidrule(lr){2-3}\cmidrule(lr){4-4}\cmidrule(lr){5-6}\cmidrule(lr){7-8}\cmidrule(lr){9-10}
& Acc & Rec & Acc & Acc & Rec & Acc & Rec & Acc & Rec \\
\midrule

\multicolumn{10}{c}{\textbf{Retrieval Directly}} \\
\midrule
Qwen3-32B (Zero-shot) & 38.72 & 20.20 & 40.24 & 36.30 & 50.09 & 13.68 & 10.58 & 42.90 & 18.37 \\
Vanilla RAG           & 45.01 & 25.85 & 39.87 & 48.32 & 55.28 & 14.22 & 29.58 & 50.50 & 37.87 \\
\midrule

\multicolumn{10}{c}{\textbf{Graph-based RAG}} \\
\midrule
LightRAG  & 40.18 & 18.90 & 33.10 & 30.90 & 39.80 &  9.40 & 18.70 & 43.20 & 36.10 \\
GraphRAG  & 55.00 & 23.38 & 44.90 & 40.84 & 47.39 & 19.32 & 28.81 & 56.98 & \underline{45.53} \\
HippoRAG  & 57.65 & 25.18 & 53.31 & 50.46 & 56.12 & 25.15 & \underline{39.71} & 57.49 & 42.17 \\
RAPTOR    & \underline{59.11} & 28.10 & 55.48 & 53.29 & 61.97 & 24.02 & 37.92 & \underline{60.11} & 40.82 \\
\midrule

\multicolumn{10}{c}{\textbf{Ours}} \\
\midrule
\rowcolor{black!8}
\textbf{MCHRAG} & \textbf{55.42} & \textbf{\underline{50.50}} & \textbf{\underline{61.50}} &
\textbf{\underline{58.60}} & \textbf{\underline{64.06}} &
\textbf{\underline{25.70}} & \textbf{38.21} &
\textbf{58.20} & \textbf{42.98} \\
\bottomrule
\end{tabular}%
}
\end{table*}

\paragraph{Local split for capacity control.}
If a bucket exceeds the maximum capacity $B_{\max}$, we perform a local binary split (spherical 2-means with farthest-point seeding)
to produce two child buckets, then recompute their prototype sets and radii. This keeps bucket size bounded and improves semantic purity.

\paragraph{Upper-layer construction (bottom-up aggregation).}
Starting from the leaf layer $\mathcal{L}_0=\mathcal{B}$, we repeatedly build an upper layer by grouping nodes into parents via the same
beam-limited nearest-prototype assignment applied to node representatives (their prototypes).
A branching constraint $|\mathrm{Ch}(p)|\le C_{\max}$ is enforced; if violated, we apply the same local binary split on child representatives.
The process terminates when the top layer satisfies $|\mathcal{R}|\le root\_max$, yielding a compact root set for efficient top-down routing Algorithm~\ref{alg:static_crt_compact}.

\subsection{Hierarchical Retrieval via Top-Down Prototype Routing}
\label{subsec:crt_query}

Given a query $q$, MCH-Query decouples coarse routing from fine reranking: it first routes the query through a \emph{semantic coarse-to-fine} prototype tree to collect a small set of leaf buckets, then reranks only the chunks inside these buckets using the exact query--chunk similarity.
The routing tree is semantic: higher layers summarize broad topics (coarse prototypes), while deeper layers progressively refine semantics with more specific prototypes and purer buckets, enabling efficient narrowing without scanning the full corpus.

\paragraph{Stage 1: Top-down prototype routing (coarse-to-fine).}
We encode and normalize the query to $\mathbf{q}\in\mathbb{S}^{d-1}$. Starting from the root set $\mathcal{R}$, MCH performs a top-down beam search. At each layer, nodes are scored by their prototype sets $\mathcal{P}(u)$:
\begin{equation}
\widetilde{s}(u\mid\mathbf{q})=\max_{\mathbf{p}\in\mathcal{P}(u)}\ \mathbf{q}^\top \mathbf{p}.
\end{equation}
Intuitively, early layers perform \emph{coarse semantic filtering}, and later layers make \emph{finer semantic decisions} within the surviving branches.

We use a default beam width $W$ and expand it when routing uncertainty is high. Concretely, if the score gap between the best and the $W$-th node at the current layer is smaller than a threshold, we temporarily increase the beam to keep more competing branches; otherwise, we keep the default $W$.

To further reduce false pruning, besides the top beam nodes, we also retain any node whose score is within a margin $\delta$ of the best score at that layer. Routing terminates when the frontier consists only of leaf buckets, denoted as $\mathcal{B}_0(\mathbf{q})$.

\paragraph{Stage 2: Exact reranking.}
The candidate set $\mathcal{C}(\mathbf{q})$ is formed by the union of chunks within $\mathcal{B}_0(\mathbf{q})$. We then compute the exact similarity $\mathbf{q}^\top \mathbf{e}_i$ and return the Top-$K$ results:
\begin{equation}
\widehat{R}_q = \operatorname{TopK}_{x_i \in \mathcal{C}(\mathbf{q})} \left(\mathbf{q}^\top \mathbf{e}_i\right).
\end{equation}

\raggedbottom

\subsection{Incremental Updates for Dynamic Corpora}
\label{subsec:crt_incremental}

We handle corpus evolution $\mathcal{D}_{t+1}=\mathcal{D}_t\cup\Delta\mathcal{D}_t$ by updating MCH \emph{incrementally}, i.e., ingesting new chunks to obtain $\mathcal{I}^{(t+1)}$ without global rebuilding. The update is strictly \emph{local}: it only modifies (i) the target leaf bucket(s) receiving new members, (ii) occasional local splits to satisfy capacity or branching constraints, and (iii) the ancestor statistics along the affected path to the root.

When a new chunk $x$ arrives, we encode it into a unit embedding $\mathbf{e}=\mathrm{norm}(f_\theta(x))$. We then route $\mathbf{e}$ through the same top-down procedure as in Section~\ref{subsec:crt_query} to obtain a small candidate leaf set $\mathcal{B}_0(\mathbf{e})$, and choose the nearest bucket by its closest prototype:
\begin{equation}
b^*=\arg\min_{b\in\mathcal{B}_0(\mathbf{e})}\ \min_{\mathbf{p}\in\mathcal{P}(b)} d(\mathbf{e},\mathbf{p}),
\end{equation}
where $\mathcal{P}(b)$ is the bucket's prototype set (single-centroid is the special case $\mathcal{P}(b)=\{\mathbf{c}_b\}$).

We decide whether $b^*$ absorbs $\mathbf{e}$ via \emph{radius gating}:
\begin{equation}
\min_{\mathbf{p}\in\mathcal{P}(b^*)} d(\mathbf{e},\mathbf{p}) \le (1+\varepsilon)\,r_{b^*},
\end{equation}
where $\varepsilon\ge 0$ controls tolerance. To prevent premature fragmentation, we employ a warm-up rule: if $|I_{b^*}|<B_{\min}$, we prefer insertion even when the radius estimate is still unstable. If the gating test fails, we create a new leaf bucket $b_{\text{new}}$ with $I_{b_{\text{new}}}=\{x\}$ and attach it locally into the tree.

\begin{table*}[!htbp]
\centering
\caption{Static full-corpus token cost (M tokens). IdxTok denotes indexing tokens and QryTok denotes query tokens. MCHRAG is highlighted; the lowest cost is underlined.}
\label{tab:static_token_cost}

\setlength{\tabcolsep}{7pt}
\renewcommand{\arraystretch}{1.15}
\small

\resizebox{\textwidth}{!}{%
\begin{tabular}{l|cc|cc|cc|cc|cc}
\toprule
\multirow{2}{*}{Method}
& \multicolumn{2}{c|}{PopQA}
& \multicolumn{2}{c|}{QuALITY}
& \multicolumn{2}{c|}{HotpotQA}
& \multicolumn{2}{c|}{MuSiQue}
& \multicolumn{2}{c}{2WikiMultiHopQA} \\
\cmidrule(lr){2-3}\cmidrule(lr){4-5}\cmidrule(lr){6-7}\cmidrule(lr){8-9}\cmidrule(lr){10-11}
& IdxTok & QryTok
& IdxTok & QryTok
& IdxTok & QryTok
& IdxTok & QryTok
& IdxTok & QryTok \\
\midrule
GraphRAG & 1847.90 & 4.30 & 101.62 & 3.88 & 2927.70 & 6.81 & 1901.90 & 4.37 & 383.91 & 2.62 \\
LightRAG & 1400.30 & 4.07 & 122.00 & 4.02 & 3139.30 & 9.12 & 1680.10 & 4.88 & 401.11 & 2.60 \\
HippoRAG & 390.81  & 2.11 & 48.10  & 3.53 & 557.70  & 1.60 & 419.20  & 1.82 & 121.88 & 2.62 \\
RAPTOR   & 46.80   & 1.90 & 18.80  & 3.41 & 101.70  & 1.66 & 39.25   & 1.71 & 78.20  & 2.59 \\
\midrule
\oursrow
\ours{MCHRAG} & \ours{\underline{0.00}} & \ours{\underline{1.59}}
              & \ours{\underline{0.00}} & \ours{\underline{3.37}}
              & \ours{\underline{0.00}} & \ours{\underline{1.59}}
              & \ours{\underline{0.00}} & \ours{\underline{1.68}}
              & \ours{\underline{0.00}} & \ours{\underline{2.57}} \\
\bottomrule
\end{tabular}%
}
\end{table*}

\begin{table*}[!htbp]
\centering
\caption{Static full-corpus time cost (hours). IdxT and QryT denote indexing and query runtime. MCHRAG is highlighted; the lowest time is underlined.}
\label{tab:static_time_cost}

\setlength{\tabcolsep}{9pt}
\renewcommand{\arraystretch}{1.15}
\small

\resizebox{\textwidth}{!}{%
\begin{tabular}{l|cc|cc|cc|cc|cc}
\toprule
\multirow{2}{*}{Method}
& \multicolumn{2}{c|}{PopQA}
& \multicolumn{2}{c|}{QuALITY}
& \multicolumn{2}{c|}{HotpotQA}
& \multicolumn{2}{c|}{MuSiQue}
& \multicolumn{2}{c}{2WikiMultiHopQA} \\
\cmidrule(lr){2-3}\cmidrule(lr){4-5}\cmidrule(lr){6-7}\cmidrule(lr){8-9}\cmidrule(lr){10-11}
& IdxT & QryT
& IdxT & QryT
& IdxT & QryT
& IdxT & QryT
& IdxT & QryT \\
\midrule
GraphRAG & 132.67 & 3.88 & 198.01 & 3.91 & 150.49 & 2.90 & 153.46 & 3.92 & 194.05 & 4.02 \\
LightRAG & 92.87 & 2.18 & 138.61 & 2.22 & 105.34 & 1.91 & 107.42 & 2.18 & 135.84 & 2.40 \\
HippoRAG & 6.93 & 1.69 & 10.34 & 1.66 & 7.86 & 1.02 & 8.01 & 1.50 & 10.13 & 1.82 \\
RAPTOR   & 3.21 & 1.21 & 4.79 & 1.30 & 3.65 & 0.99 & 3.72 & 1.18 & 4.70 & 1.73 \\
\midrule
\oursrow
\ours{MCHRAG} & \ours{\underline{1.34}} & \ours{\underline{1.11}}
              & \ours{\underline{2.00}} & \ours{\underline{1.15}}
              & \ours{\underline{1.52}} & \ours{\underline{0.83}}
              & \ours{\underline{1.55}} & \ours{\underline{1.14}}
              & \ours{\underline{1.96}} & \ours{\underline{1.56}} \\
\bottomrule
\end{tabular}%
}
\end{table*}

To maintain bounded leaf capacity and bounded branching, we enforce $|I_b|\le B_{\max}$ and $|\mathrm{Ch}(n)|\le C_{\max}$. If violated, we apply a \emph{local binary split} (spherical 2-means) on the bucket members or on the child representatives, respectively. Importantly, splits and pointer updates remain localized.

Finally, we update statistics only along the ancestor path from the modified leaf to the root. 
For each affected internal node, we recompute its prototypes and centroid and radius from the updated children, using the same definitions as in static construction (Section~\ref{sec:static_crt}). 
Thus, the update cost is dominated by the routing depth and small local recomputations, avoiding any global re-indexing. 
During querying, MCH still performs exact reranking with the true similarity $\mathbf{q}^\top\mathbf{e}_i$. 
Algorithm~\ref{alg:crt_update} summarizes the incremental update procedure.

\raggedbottom
\section{Experiments}

\textbf{Datasets}. We evaluate on PopQA~\cite{mallen2023notrust}, QuALITY~\cite{pang2021quality}, HotpotQA~\cite{yang2018hotpotqa}, MuSiQue~\cite{trivedi2022musique}, and 2WikiMultiHopQA~\cite{ho-etal-2020-constructing}, covering long-context reading, open-domain QA with distractors, and multi-hop reasoning. Following DIGIMON~\cite{zhou2025graphsrag}, we convert each benchmark into a unified \emph{corpus--question} format and sample 1,000 validation questions per dataset.

\textbf{Baselines}. We compare MCHRAG with retrieval-free generation, flat dense retrieval, and representative structured RAG systems, including Direct LLM (Qwen3-32B without retrieval), Vanilla RAG, LightRAG~\cite{lightrag}, GraphRAG~\cite{graphrag}, HippoRAG~\cite{HippoRAG}, and RAPTOR~\cite{raptor}. We exclude pure ANN backends (e.g., HNSW/IVF/ScaNN) as standalone baselines because our focus is end-to-end RAG indexing frameworks that jointly affect retrieval quality, token cost, and update behavior; ANN methods are complementary accelerators and can be combined with routed leaf-level search. In the dynamic setting, each method is initialized on 50\% of the corpus and expanded in five 10\% rounds, comparing incremental maintenance with full rebuild.

\textbf{Metrics}. We report effectiveness (Accuracy and Recall), efficiency (runtime and LLM token usage for construction and querying), and incremental index behavior (e.g., bucket count, entropy, redundancy, and routing statistics when available).

\textbf{Implementation}. We use Qwen3-32B~\cite{yang2025qwen3} as the reader and BGE-m3~\cite{bge_m3} as the embedding model. All methods share the same preprocessing pipeline with a chunk size of 400 tokens. For MCHRAG, each node stores up to three prototypes unless otherwise stated.

\raggedbottom

\subsection{Retrieval Quality}
\label{subsec:retrieval_quality}

We compare MCHRAG with representative baselines on five benchmarks: PopQA, QuALITY, HotpotQA, MuSiQue, and 2WikiMultiHopQA. Table~\ref{tab:retrieval_quality} reports query-level Accuracy (Acc) and Recall (Rec) under the same corpus--question setting. We summarize the main findings as follows.

\textbf{Obs.\ 1. Retrieval is essential; direct LLM answering performs worst.}
Across all benchmarks, direct zero-shot answering by Qwen3-32B~\cite{yang2025qwen3} yields the lowest Acc and Rec, while adding dense retrieval (Vanilla RAG~\cite{lewis2020retrieval}) consistently improves performance, especially recall on multi-hop tasks.

\textbf{Obs.\ 2. Structured baselines help, but their gains are dataset-dependent.}
Graph- and hierarchy-based methods improve complex retrieval, but their advantages vary across datasets. HippoRAG~\cite{HippoRAG} and RAPTOR~\cite{raptor} are generally strong on multi-hop benchmarks, GraphRAG~\cite{graphrag} is competitive on some open-domain cases, and LightRAG~\cite{lightrag} is more sensitive to corpus characteristics and noise.

\textbf{Obs.\ 3. MCHRAG achieves the strongest recall, especially under distractors.}
MCHRAG obtains the best recall on PopQA (50.50) and HotpotQA (64.06). On PopQA, it substantially improves over the strongest baseline (28.10 $\rightarrow$ 50.50), indicating much better evidence coverage under heavy distractors and entity ambiguity. On HotpotQA, it also surpasses the best structured baseline (64.06 vs.\ 61.97), suggesting fewer early-hop misses. On MuSiQue and 2WikiMultiHopQA, MCHRAG remains competitive in recall (38.21 and 42.98) while maintaining strong accuracy.

\textbf{Obs.\ 4. Accuracy remains consistently competitive.}
Although accuracy also depends on generation and dataset characteristics (e.g., QuALITY emphasizes deep single-document reading), MCHRAG remains among the top methods and achieves the best Acc on QuALITY (61.50) and HotpotQA (58.60).

Overall, MCHRAG is particularly effective for evidence discovery in long-context settings: it improves recall under distractors and across multi-hop retrieval while remaining competitive in accuracy, supporting the effectiveness of its coarse-to-fine semantic routing design.

\raggedbottom

\subsection{Static Construction Efficiency}
\label{subsec:static_efficiency}

We measure end-to-end static indexing cost, including chunking, embedding, and method-specific construction, from two perspectives: indexing token consumption (IdxTok, in million LLM tokens) and indexing runtime (IdxT, in hours). Results are summarized in Table~\ref{tab:static_token_cost} and Table~\ref{tab:static_time_cost}.

\textbf{Obs.\ 1. MCHRAG is truly token-free at indexing time.}
MCHRAG incurs zero indexing token cost on all datasets (IdxTok = 0.00M), whereas graph-based systems consume substantial tokens during construction. On PopQA, for example, GraphRAG~\cite{graphrag} and LightRAG~\cite{lightrag} require 1847.90M and 1400.30M tokens, while even RAPTOR~\cite{raptor} still uses 46.80M.

\textbf{Obs.\ 2. MCHRAG achieves the lowest static indexing time across all benchmarks.}
MCHRAG consistently delivers the smallest indexing runtime, ranging from 1.34h to 2.00h across datasets. In contrast, GraphRAG~\cite{graphrag} and LightRAG~\cite{lightrag} require tens to hundreds of hours, reflecting the overhead of graph construction and LLM-dependent preprocessing.

\textbf{Obs.\ 3. Token-free construction translates into practical scalability.}
By removing LLM-driven construction stages, MCHRAG remains lightweight to build and avoids repeated expensive rebuilding, providing a strong basis for the dynamic-corpus evaluation.

\begin{figure}[t]
  \centering
  \includegraphics[width=\linewidth]{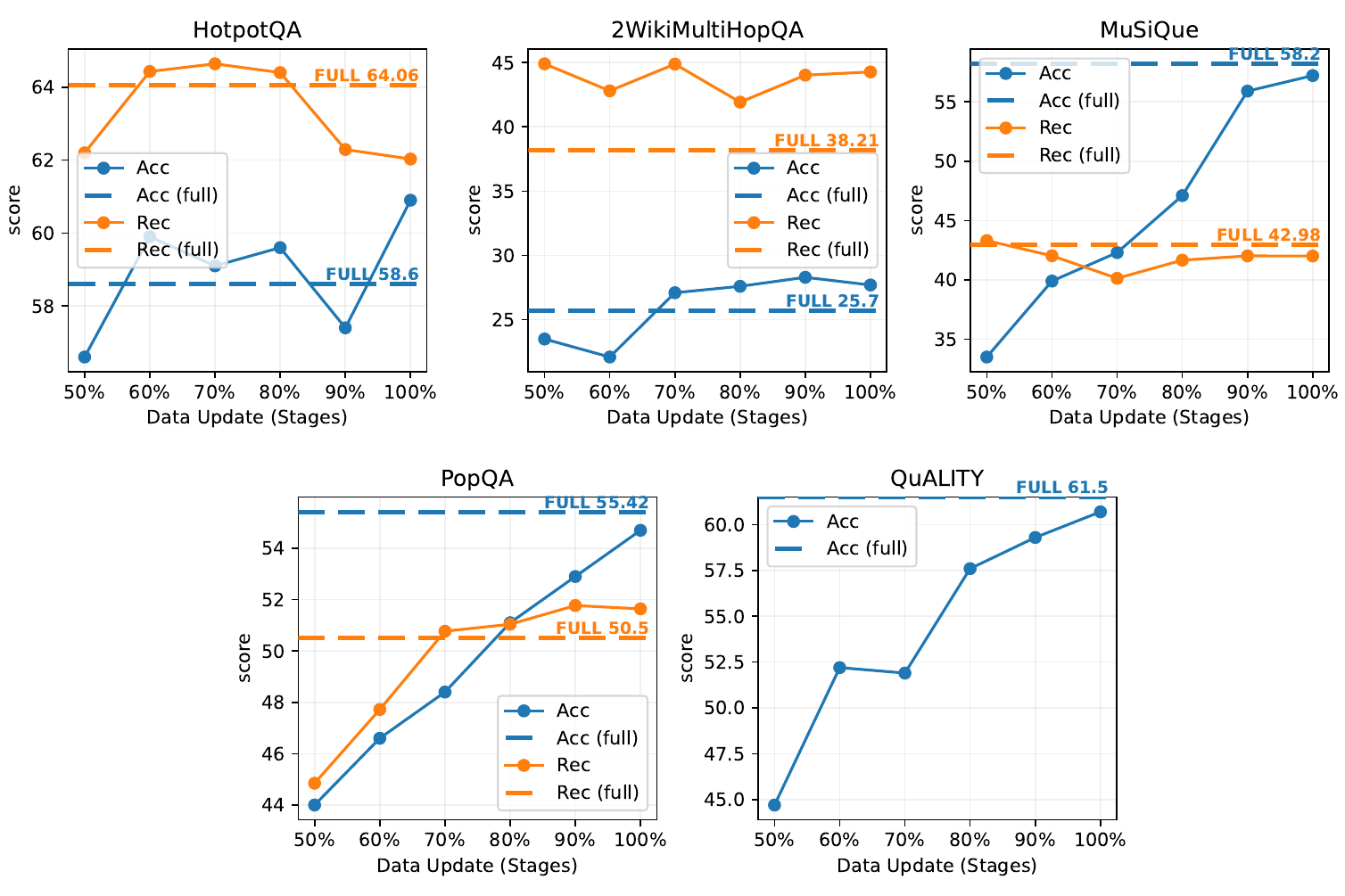}
  \caption{Acc and Rec of MCHRAG under dynamic updates from 50\% to 100\% corpus coverage across datasets. Solid lines show incremental indexing results at each stage, while dashed lines denote the corresponding full-rebuild performance.}
  \label{fig:q3_acc_rec}
\end{figure}

\begin{figure}[t]
  \centering
  \includegraphics[width=\columnwidth]{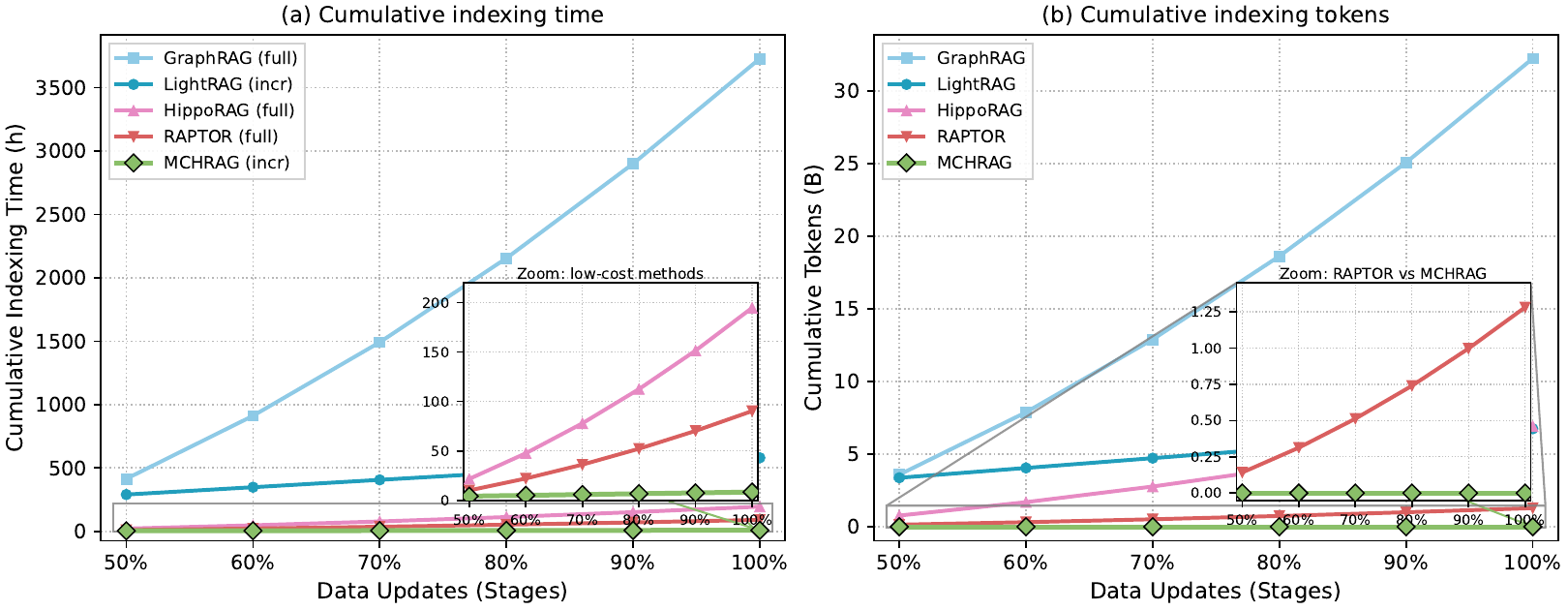}
  \caption{Cumulative indexing time and indexing tokens during dynamic updates (50\% to 100\% coverage; summed across datasets). MCHRAG maintains low build time and zero indexing tokens, while graph-based baselines accumulate high overhead.}
  \label{fig:q4_cum_cost}
\end{figure}
\subsection{Query \& Incremental Update Efficiency}

We evaluate MCHRAG under incremental corpus growth (50\% to 100\% in 10\% steps) without full rebuilding, measuring query-time efficiency and maintenance cost. Specifically, we report routed candidate size, gold evidence coverage, query latency, and cumulative update cost in time and tokens.

\textbf{Obs.\ 1. MCHRAG preserves retrieval quality under dynamic growth, close to full rebuild.}
Figure~\ref{fig:q3_acc_rec} shows that as corpus coverage increases, MCHRAG’s accuracy and recall improve or remain stable across datasets, gradually approaching the full-corpus reference. PopQA and QuALITY benefit consistently from added coverage, while multi-hop benchmarks show no noticeable quality drift, suggesting that incremental maintenance remains close to rebuild quality.

\begin{figure}[t]
  \centering
  \begin{subfigure}[t]{0.495\linewidth}
    \centering
    \includegraphics[width=\linewidth]{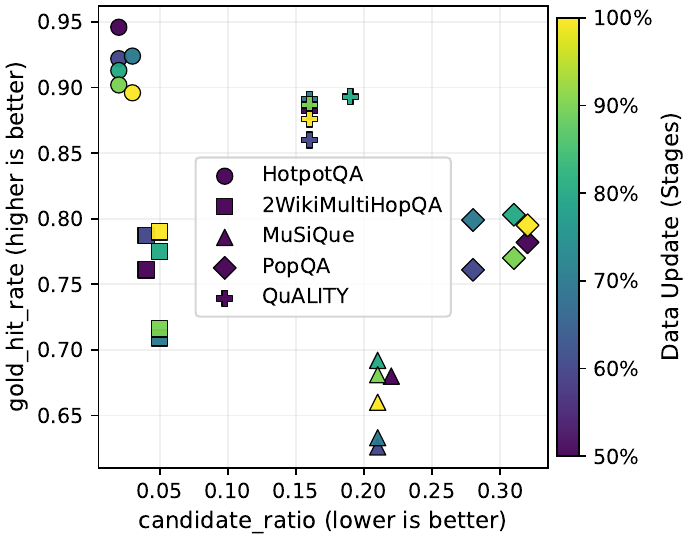}
    \caption{Trade-off curve.}
    \label{fig:q3_tradeoff}
  \end{subfigure}\hfill
  \begin{subfigure}[t]{0.495\linewidth}
    \centering
    \includegraphics[width=\linewidth]{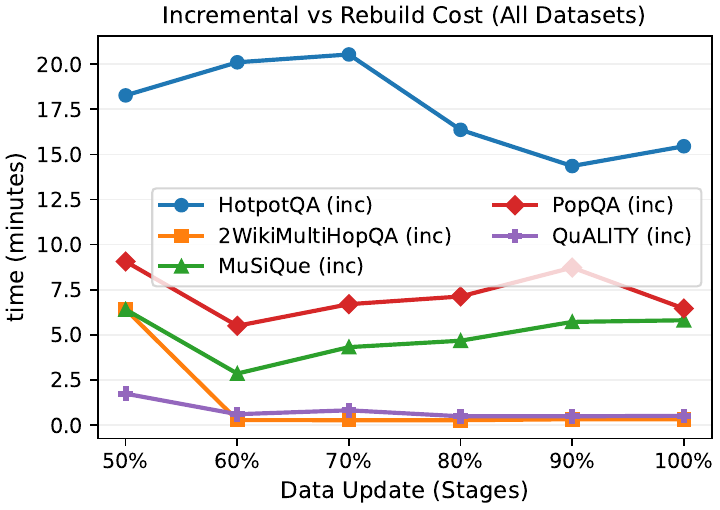}
    \caption{Update cost.}
    \label{fig:q3_inc_vs_rebuild}
  \end{subfigure}

  \caption{\textbf{Query \& incremental update efficiency.}
\textbf{(a)} Trade-off between candidate ratio (lower) and gold-hit rate (higher) over update stages.
\textbf{(b)} Cumulative cost under corpus growth (50\% to 100\%): incremental updates remain cheaper than full rebuild.}
  \label{fig:q3_overview}
\end{figure}

\textbf{Obs.\ 2. MCHRAG bounds query cost with small routed candidates while sustaining strong gold-hit coverage.}
Figure~\ref{fig:q3_tradeoff} shows that MCHRAG stays in a favorable region: it keeps candidate sets small on multi-hop datasets such as HotpotQA without sacrificing gold evidence, and uses a moderately larger but still bounded candidate set on distractor-heavy PopQA to handle ambiguity while maintaining strong hit rates. This indicates that hierarchical semantic routing compresses the search space without over-pruning true evidence.

\textbf{Obs.\ 3. Incremental maintenance remains lightweight and avoids rebuild overhead.}
Figure~\ref{fig:q3_inc_vs_rebuild} shows that per-stage insertion cost stays low and does not grow explosively with corpus size, because updates are confined to a small number of buckets and ancestor nodes rather than requiring global recomputation.

\textbf{Obs.\ 4. Cumulative construction cost highlights the advantage of token-free indexing.}
Figure~\ref{fig:q4_cum_cost} aggregates construction cost across datasets over successive updates. Graph-based baselines accumulate substantial overhead in both wall-clock time and LLM tokens, whereas MCHRAG maintains low cumulative indexing time and exactly zero indexing tokens throughout. This confirms the practical benefit of token-free incremental maintenance as corpora evolve.

Overall, MCHRAG achieves efficient query-time routing through bounded candidates with strong evidence coverage, while supporting scalable incremental updates that are substantially cheaper than rebuild-based graph construction in both runtime and LLM token consumption.

\begin{figure}[t]
  \centering
  \includegraphics[width=\columnwidth]{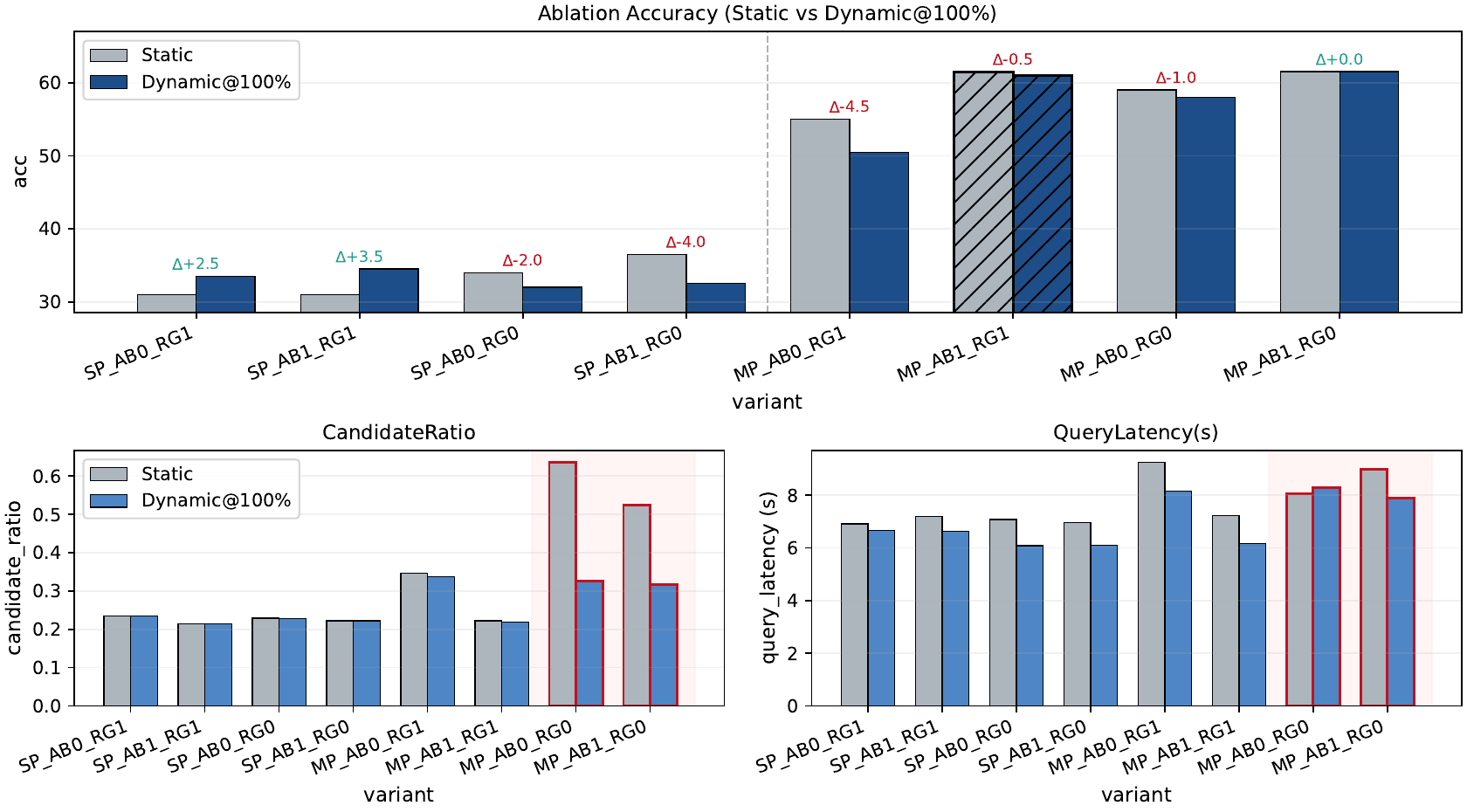}
  \caption{Ablation under static indexing and dynamic growth at 100\% corpus coverage. We report Accuracy, Candidate Ratio (fraction of the corpus visited at query time), and Query Latency. Variants toggle SP or MP (single or multi-centroid), AB0 or AB1 (fixed or adaptive beam), and RG0 or RG1 (radius gating off or on). $\Delta$ denotes the Accuracy change from static to dynamic for the same variant.}
  \label{fig:ablation_merged}
\end{figure}

\subsection{Ablation Study}
\label{subsec:ablation}

We conduct an ablation study to quantify how three components multi-centroid bucket representation, adaptive routing, and radius gating—contribute to retrieval effectiveness and efficiency under both static indexing and dynamic corpus growth.
Figure~\ref{fig:ablation_merged} compares variants in terms of Accuracy (higher is better), Candidate Ratio (fraction of the corpus visited at query time; lower is better), and Query Latency (lower is better).
Overall, the complete MCHRAG design provides the best balance: it maintains high accuracy after extensive incremental updates while keeping candidate size and latency bounded.
Multi-prototype buckets improve robustness to update-induced degradation without increasing the candidate ratio, indicating that gains come from better representation rather than wider search.
Adaptive routing further improves accuracy in ambiguous cases with negligible impact on latency.

Crucially, radius gating is essential for long-term index health: disabling it leads to degraded bucket purity as new chunks accumulate, which in turn hurts accuracy and increases search cost.
These results confirm that MCHRAG’s benefits stem from the combination of richer bucket representation, uncertainty-aware routing, and growth-aware insertion control, rather than brute-force candidate expansion.

\section{Conclusion}
We presented MCHRAG, a token-free hierarchical semantic routing framework for retrieval-augmented generation over dynamically growing long-text corpora. MCHRAG builds a Multi-Centroid Hierarchical routing tree directly in embedding space, removing the need for LLM-based summarization or graph construction during indexing and maintenance. Its top-down local update rule supports incremental corpus growth without global rebuilding while preserving coarse-to-fine retrieval. Experiments on long-context and multi-hop QA benchmarks show that MCHRAG achieves zero indexing token cost, substantially lower construction and update latency, and competitive or improved retrieval quality, especially recall under distractor-heavy settings. These results suggest that vector-only semantic routing is a practical foundation for dynamic knowledge bases. In future work, we plan to study lightweight bucket-to-bucket bridging for stronger multi-hop retrieval while preserving token-free local maintenance.

\bibliographystyle{ACM-Reference-Format}
\bibliography{sample-base}
\end{document}